\documentclass[conference]{IEEEtran}
\usepackage[shortlabels]{enumitem}
\usepackage[nospace,noadjust]{cite}
\usepackage{float}
\usepackage{graphicx} 
\usepackage{epsfig} 
\usepackage{amsmath,amsthm,amssymb}  
\usepackage{float}
\usepackage{cases,setspace,adjustbox}
\usepackage{array}
\usepackage[update,prepend]{epstopdf}
\usepackage{eqparbox}
\usepackage{url}
\usepackage{caption, subcaption}
\usepackage{xcolor}
\usepackage{mathtools}
\usepackage{bbm}
\usepackage{multirow}
\usepackage{multicol}

\usepackage[acronym]{glossaries}
\usepackage{comment}
\usepackage{xcolor}
\newcommand*\circled[1]{\kern-2.5em%
  \put(0,4){\color{white}\circle*{11}}\put(0,4){\circle{11}}%
  \put(-3,0){\color{black}\large#1}~~}
\setacronymstyle{long-short}

\newacronym{3gpp}{3GPP}{3rd Generation Partnership Project}
\newacronym{5G}{5G}{fifth-generation}
\newacronym{6G}{6G}{Sixth-generation}
\newacronym{bs}{BS}{base station}
\newacronym{gnb}{gNB}{next-generation Node B}
\newacronym{nr}{NR}{New Radio}
\newacronym{ue}{UE}{user equipment}

\newacronym{dcs}{DCS}{Dynamic cell sizing}
\newacronym{embb}{eMBB}{enhanced mobile broadband}
\newacronym{mmtc}{mMTC}{massive machine-type communication}
\newacronym{qos}{QoS}{quality of service}
\newacronym{urllc}{URLLC}{ultra-reliable low-latency communication}

\newacronym{bler}{BLER}{block error rate}
\newacronym{cqi}{CQI}{channel quality indicator}
\newacronym{csi}{CSI}{channel state information}
\newacronym{dl}{DL}{downlink}
\newacronym{los}{LoS}{line-of-sight}
\newacronym{mcs}{MCS}{modulation and coding scheme}
\newacronym{mimo}{MIMO}{multiple-input multiple-output}
\newacronym{mmwave}{mmWave}{millimeter-wave}
\newacronym{nlos}{NLoS}{non-line-of-sight}
\newacronym{sinr}{SINR}{signal-to-interference-plus-noise ratio}
\newacronym{upa}{UPA}{uniform planar array}

\newacronym{edf}{EDF}{earliest deadline first}
\newacronym{fcfs}{FCFS}{first-come-first-served}
\newacronym{fifo}{FIFO}{first-in-first-out}
\newacronym{hol}{HoL}{head-of-line}
\newacronym{pf}{PF}{proportional fair}
\newacronym{rr}{RR}{round robin}

\newacronym{cdf}{CDF}{cumulative distribution function}
\newacronym{ci}{CI}{confidence interval}

\usepackage{siunitx}
\begin{document}
\title{Dynamic Cell Sizing Beyond Load: Deadline Pressure for Heterogeneous 6G Traffic}
\author{Sneihil Gopal, Senior Member, IEEE,
        and Webert Montlouis, Fellow, IEEE\\
Emails: \{sneihil.gopal, webert\_montlouis\}@ieee.org}
\maketitle
\begin{abstract}
Dynamic cell sizing (DCS) adapts cell coverage to changing network conditions, but traditional load-based control may not effectively capture the urgency of heterogeneous, deadline-constrained traffic. This paper investigates whether aggregate load alone is a sufficient control signal for DCS in a two-cell 28 GHz network that supports ultra-reliable low-latency communication (URLLC), enhanced mobile broadband (eMBB), and massive machine-type communication (mMTC) traffic. We formulate a cell-level deadline-pressure metric that integrates the service demand indicated by queued traffic and remaining packet deadlines, along with the competition for available spatial streams. Deadline-pressure DCS is evaluated against fixed-cell operation and a load-only DCS baseline across ten scenarios with varying traffic densities, antenna and beam resources, and bandwidths. Results from 100 Monte Carlo trials per scenario demonstrate that the two control signals behave similarly under moderate stress levels but diverge significantly when inter-cell deadline pressure becomes highly asymmetric. In high-stress scenarios, deadline-pressure DCS reduces URLLC deadline misses by $\mathbf{40.8\,\%}$ to $\mathbf{60.3\,\%}$ and mMTC misses by $\mathbf{45.2\,\%}$ to $\mathbf{79.7\,\%}$, while maintaining positive throughput gains. eMBB also benefits, though its improvements are more variable since the fixed-cell miss rate is already low in several high-density scenarios. Conversely, load-only DCS becomes almost inactive in certain high-density situations because the cells seem similarly occupied, despite significantly different deadline pressures. Further experiments confirm that the observed improvements are not confined to just one resizing configuration. Overall, the results indicate that incorporating deadline urgency into the
cell-stress signal enables DCS to respond to service conditions that aggregate load alone can fail to capture.
\end{abstract}
\section{Introduction}
\label{sec:introduction}
\gls{6G} networks are expected to support increasingly heterogeneous traffic over a common radio infrastructure, with service requirements spanning high throughput, stringent latency and reliability, and massive connectivity~\cite{saad2020vision,popovski2018urllc,bockelmann2018towards}. In particular, \gls{urllc}, \gls{embb}, and \gls{mmtc} place different demands on shared radio resources and tolerate congestion differently. A level of resource occupancy that remains acceptable for one traffic class may cause deadline violations for another. Consequently, the amount of traffic assigned to a cell does not necessarily indicate how urgently that traffic must be served. \gls{dcs}, also referred to as cell zooming or cell breathing, provides a mechanism for adapting coverage as network conditions change. By expanding or contracting neighboring cells, users can be redistributed in response to spatial traffic variations, load imbalance, or energy objectives~\cite{niu2010cell,demirci2018cell}. In \gls{mmwave} systems, this adaptation is particularly relevant because service capacity depends strongly on directional beamforming, spatial-stream availability, and user geometry. Subsequent work has extended this idea through data-driven control, traffic-responsive adaptation, learning-based cell breathing, and joint cell zooming and sleeping~\cite{jiang2018datadriven,dahal2022energy,lee2022multiagent,liu2023joint}. These studies establish that coverage need not remain static and that different forms of network-state information can guide resizing decisions.

A key question, therefore, is which network-state information should drive those decisions. Aggregate load is a natural control signal because it captures competition for available resources. However, it does not distinguish between
queued traffic that can tolerate additional delay and traffic that must be served quickly to avoid deadline expiration. This difference is well recognized at the scheduling layer, where deadline-sensitive and throughput-oriented services can require different resource-allocation
decisions~\cite{liu1973scheduling,anand2020joint}, and may also be important when adapting cell coverage. This motivates the central question of this study: \emph{Is aggregate load alone an adequate control signal for dynamic cell sizing under heterogeneous deadline-constrained traffic?} We examine this question by comparing load-only resizing with resizing driven by \emph{deadline pressure}, which represents the service demand implied by queued traffic and remaining packet deadlines together with competition for available spatial streams.

The objective is not to introduce a fundamentally new class of \gls{dcs}
algorithms, but to examine how the information used to drive resizing affects network behavior while keeping the underlying resizing mechanism and network conditions broadly consistent. The study uses a packet-level two-cell $28$~GHz \gls{mmwave} network with mixed \gls{urllc}, \gls{embb}, and \gls{mmtc} traffic. The contributions of this work are threefold. First, we formulate a cell-level deadline-pressure signal that represents
queued demand and packet urgency relative to available spatial resources.
Second, we provide a paired comparison of fixed-cell operation, load-only
\gls{dcs}, and deadline-pressure \gls{dcs} under identical traffic and channel realizations within a common coverage-adaptation framework. Third, we show that the two control signals can lead to substantially different resizing behavior under high stress, where a load-only controller can become nearly inactive even when neighboring cells exhibit strongly asymmetric deadline pressure. We further test this behavior across ten operating scenarios to determine whether the observed gains depend on resizing aggressiveness or additional predictive logic.

The remainder of this paper is organized as follows.
Section~\ref{sec:related_work} reviews related work on dynamic cell resizing and deadline-aware resource management. Section~\ref{sec:system_model} presents the system model. Section~\ref{sec:dcs} introduces the deadline-pressure representation and resizing procedure. Section~\ref{sec:evaluation} describes the evaluation methodology. Section~\ref{sec:results} presents the results and discussion. Section~\ref{sec:conclusion} concludes the paper.
\section{Related Work}
\label{sec:related_work}
Dynamic adaptation of cell coverage has been studied for traffic redistribution, load balancing, and energy efficiency. Early cell-zooming and cell-breathing approaches used traffic load, user requirements, and channel conditions~\cite{niu2010cell,demirci2018cell}, while later work incorporated historical traffic, learning-based control, and joint cell zooming and sleeping~\cite{jiang2018datadriven,dahal2022energy,
lee2022multiagent,liu2023joint}. Service-utility formulations have also combined \gls{qos} and energy objectives~\cite{zhang2024service}. These studies show that \gls{dcs} can exploit network-state information beyond simple user counts. The choice of control signal becomes particularly important in \gls{mmwave} networks, where directional operation couples service capacity to beam availability, spatial-stream resources, propagation conditions, and user geometry~\cite{giordani2019tutorial}. Consequently, a coverage change can affect both user association and the service opportunity available after reassociation, making aggregate occupancy alone a potentially incomplete indicator for resizing decisions. A complementary body of work addresses heterogeneous service requirements at the scheduling layer. The classical \gls{edf} principle prioritizes deadline urgency~\cite{liu1973scheduling}, while joint \gls{urllc} and \gls{embb} scheduling shows that latency-sensitive and throughput-oriented traffic can require different resource-allocation decisions~\cite{anand2020joint}. However, these works do not examine packet deadline urgency as a control signal for adapting cell coverage. This paper addresses that gap by comparing load-only and deadline-pressure control within a common \gls{dcs} framework. The load-only signal represents competition through queued users relative to available spatial streams, while deadline pressure additionally captures the service demand implied by queued traffic and remaining packet deadlines. The comparison therefore tests whether packet urgency provides useful information beyond aggregate load for coverage adaptation in a directional \gls{mmwave} network.
\section{System Model}
\label{sec:system_model}
We consider a two-cell \gls{dl} \gls{mmwave} network serving heterogeneous \gls{urllc}, \gls{embb}, and \gls{mmtc} traffic. Time is slotted with slot duration $T_s$. We use a two-cell topology to isolate the effect of the coverage-control signal on redistribution between neighboring cells without introducing network-wide coordination effects. The \glspl{bs} are separated
by distance $D_{\mathrm{BS}}$, and cell $i\in\{1,2\}$ has an effective radius $R_i(t)\in[R_{\min},R_{\max}]$ at time $t$. Fixed-cell operation maintains the initial radii, while \gls{dcs} permits coordinated contraction and expansion of the two cells. Let $d_{k,i}(t)$ denote the distance between \gls{ue} $k$ and \gls{bs} $i$. Association is based on the normalized distance
\begin{equation}
\phi_{k,i}(t) = \frac{d_{k,i}(t)}{R_i(t)},
\label{eq:association_cost}
\end{equation}
with each user assigned to the cell having the lower association cost. A $3.5\%$ hysteresis margin limits unnecessary reassociation when the preferred cell changes. Radius adaptation also modifies the transmit-power offset relative to the initial radius, so a coverage change affects both the association boundary and the radio conditions experienced after reassociation.

Each cell employs $M$ antenna elements and $B$ directional beams. The number of simultaneously available spatial streams is
\begin{equation}
S=\min\left\{B,\left\lfloor\frac{M}{M_s}\right\rfloor,S_{\max}\right\}, 
\end{equation}
where $M_s$ is the nominal number of antenna elements per stream and $S_{\max}$ is the maximum spatial multiplexing order, set to $M_s=8$ and $S_{\max}=32$ in this work. Propagation follows the \gls{3gpp} urban microcell \gls{los} model~\cite{3GPP38901}, with shadowing, directional array gain, beam-pointing error, residual intra-cell leakage, and inter-cell interference included in the link calculation. For a scheduled user $k$ served by cell $i$, the instantaneous rate is
\begin{equation}
r_{k,i}(t) = W_s\min\left\{\log_2\!\left(1+\gamma_{k,i}(t)\right),\eta_{\max}\right\},
\end{equation}
where $W$ is the system bandwidth, $W_s$ is the effective bandwidth available to the scheduled spatial stream, $\gamma_{k,i}(t)$ is the received \gls{sinr}, and $\eta_{\max}$ is the maximum spectral efficiency. Packet delivery is additionally governed by an \gls{sinr}-dependent \gls{bler} model. The effective stream bandwidth $W_s$ determines the instantaneous packet-service rate, while the system bandwidth $W$ is used later to normalize deadline pressure.

Each active \gls{ue} belongs to a traffic class
$c_k\in\{\mathrm{URLLC},\mathrm{eMBB},\mathrm{mMTC}\}$. For traffic class $c$, $L_c$ denotes the packet size, $\tau_c$ the mean interarrival time, and $T_c^{\mathrm{dl}}$ the maximum time allowed between packet arrival and delivery. Packet arrivals follow independent Poisson processes. If packet $n$ of user $k$ arrives at time $a_{k,n}$, its absolute deadline is $t_{k,n}^{\mathrm{dl}}=a_{k,n}+T_{c_k}^{\mathrm{dl}}$, and $q_{k,n}(t)$ denotes its remaining number of bits at time $t$. Packets remain queued until successfully delivered or until their deadlines expire. Queue occupancy alone therefore does not fully describe the service state of a cell. Two cells can have similar numbers of backlogged users while facing substantially different service urgency because their queued packets have different remaining times to deadline and residual packet sizes. Section~\ref{sec:dcs} uses this distinction to construct a deadline-pressure signal that relates queued demand and packet urgency to nominal service capacity.
\section{Deadline Pressure for Dynamic Cell Sizing}
\label{sec:dcs}
We use \emph{cell stress} to describe the degree to which current traffic demand challenges the service capacity available within a cell and thereby motivates coverage adaptation. We compare two representations of this condition within a common coverage-adaptation framework: a load-only representation and a deadline-pressure representation. The load-only representation characterizes cell stress through the number of backlogged users competing for available spatial streams, while the deadline-pressure representation additionally accounts for the urgency of queued traffic. This
distinction is important because similar queue occupancy does not necessarily imply similar service demand before packet expiration. The two controllers use the same coordinated radius-adjustment structure but differ in the information and acceptance conditions used to determine when and where coverage should be adjusted.

\subsection{Deadline-Pressure Representation}
\label{subsec:pressure}
For deadline-pressure \gls{dcs}, cell stress is represented through two complementary components. The \emph{demand-side} component captures the service demand implied by queued traffic and its remaining time to deadline, while the \emph{contention-side} component captures the number of backlogged users competing for available spatial streams.

Let $\mathcal{U}_i(t)$ denote the set of backlogged users associated with cell $i$ and available for service at time $t$, and let $\mathcal{Q}_k(t)$ denote the queued packets of user $k$. The deadline-weighted service demand of cell $i$ is represented as 
\begin{equation}
r_i^{\mathrm{req}}(t)
=
\sum_{k\in\mathcal{U}_i(t)}
\sum_{n\in\mathcal{Q}_k(t)}
\frac{q_{k,n}(t)}
{\max\!\left(t_{k,n}^{\mathrm{dl}}-t,T_s\right)},
\label{eq:required_deadline_rate}
\end{equation}
where $q_{k,n}(t)$ is the remaining number of bits in packet $n$ and $t_{k,n}^{\mathrm{dl}}$ is its absolute deadline. Eq.~\eqref{eq:required_deadline_rate} increases with queued data and as the remaining time to deadline decreases, so a packet closer to expiration contributes more than an equally sized packet with a later deadline. The quantity therefore serves as a deadline-weighted urgency measure rather than an exact schedulability test.

To compare this demand across cells with different radio resources, it is normalized by the nominal service capacity
$C^{\mathrm{nom}}=SW\rho_s\eta_0$, where $S$ is the number of available spatial streams, $W$ is the system bandwidth, $\rho_s$ is the nominal resource fraction used for pressure normalization, and $\eta_0$ is a nominal spectral efficiency. The resulting demand-side pressure is $P_i^{\mathrm D}(t)=r_i^{\mathrm{req}}(t)/C^{\mathrm{nom}}$, while the contention-side pressure is $P_i^{\mathrm Q}(t)=|\mathcal{U}_i(t)|/S$. The overall cell pressure is 
\begin{equation}
P_i(t)
=
\min\!\left[
P_{\max},
w_{\mathrm D}P_i^{\mathrm D}(t)
+
w_{\mathrm Q}P_i^{\mathrm Q}(t)
\right],
\label{eq:cell_pressure}
\end{equation}
where $w_{\mathrm D}$ and $w_{\mathrm Q}$ weight the demand-side and contention-side components, and $P_{\max}$ limits extreme values. Unlike queue occupancy alone, Eq.~\eqref{eq:cell_pressure} distinguishes cells with similar backlogs but different deadline urgency.

\subsection{Coverage Resizing and Load-Only Baseline}
\label{subsec:pressure_resizing}
The controller evaluates cell pressure over periodic control intervals to avoid reacting to slot-level fluctuations. The interval-averaged pressure is then exponentially smoothed so that resizing decisions reflect persistent rather than transient changes in cell stress. Let $\mathcal{T}_m$ denote the set of slots in interval $m$. The mean pressure is $\bar{P}_i[m]=|\mathcal{T}_m|^{-1}\sum_{t\in\mathcal{T}_m}P_i(t)$ and is
smoothed as $\widetilde{P}_i[m]=\alpha_P\bar{P}_i[m]+
(1-\alpha_P)\widetilde{P}_i[m-1]$, where $\alpha_P$ is the filter coefficient. The cell with the higher filtered
pressure is designated the \emph{donor} and its neighbor the
\emph{receiver}. Resizing is triggered when the donor exceeds its activation threshold, the receiver remains below its pressure limit, and the pressure ratio and inter-cell difference indicate sufficient imbalance. The same donor-receiver direction must persist across consecutive control
intervals, and accepted radius updates are separated by a minimum interval to avoid rapid or reversing adaptations. Once triggered, the donor contracts by $\Delta R$ and the receiver expands by the same amount, subject to $R_{\min}$ and $R_{\max}$. The new radii modify the association costs in Eq.~\eqref{eq:association_cost} and identify candidate users for reassociation. A candidate user $k$ is retained only if
$\widehat{r}_{k,\mathrm{rec}}\geq \beta_r\widehat{r}_{k,\mathrm{don}}$, where $\widehat{r}_{k,j}$ is the estimated effective rate for user $k$ in cell $j\in\{\mathrm{rec},\mathrm{don}\}$ after accounting for link quality and scheduling share, and $\beta_r$ is the minimum effective-rate retention ratio. This condition prevents reassociation to a receiver that would substantially degrade the user's service opportunity.

Eligible users are ranked according to how strongly the new association geometry favors the receiver, and candidate transfer sets are evaluated by their effect on peak pressure and inter-cell pressure imbalance. Let $\mathbf{P}=[P_1,P_2]$ and $\mathbf{P}'=[P_1',P_2']$ denote the cell pressures before and after a candidate transfer. The pressure objective is
\begin{equation}
J_P
=
\left[\max(\mathbf{P})-\max(\mathbf{P}')\right]
+
\left[|P_1-P_2|-|P_1'-P_2'|\right].
\label{eq:pressure_objective}
\end{equation}
The two terms in Eq.~\eqref{eq:pressure_objective} reward reductions in peak pressure and inter-cell imbalance, respectively. A transfer set is accepted only when both quantities improve by prescribed minimum amounts, and the
feasible set with the largest $J_P$ is selected. No throughput,
class-specific, or predicted deadline-deficit term enters the objective, so deadline awareness enters the resizing decision through the pressure representation itself.

For comparison, the load-only baseline represents cell stress as
$L_i(t)=|\mathcal{U}_i(t)|/S$, which measures the number of backlogged users per available spatial stream without accounting for packet size or remaining time to deadline. Load is averaged and filtered over the same control intervals, and resizing is triggered using load-specific thresholds on donor load, receiver load, load ratio, and inter-cell load difference. The controller then applies the same coordinated radius adjustment and geometry-based reassociation, but does not use the effective-rate gate or the pressure objective in Eq.~\eqref{eq:pressure_objective}. The two controllers otherwise share the radius limits, radius step, association hysteresis,
minimum interval between radius updates, reassociation cap, and handover model. Their activation and persistence thresholds are set separately because the load and pressure signals operate on different numerical scales.
\section{Evaluation Methodology}
\label{sec:evaluation}
We evaluate fixed-cell operation, load-only \gls{dcs}, and deadline-pressure \gls{dcs} using packet-level Monte Carlo simulation. We compare the two cell-stress representations under common traffic, propagation, association, scheduling, and handover conditions, while allowing signal-specific trigger
thresholds for load and deadline pressure. Table~\ref{tab:sim_params} summarizes the principal simulation and control parameters.

We model \gls{urllc}, \gls{embb}, and \gls{mmtc} traffic using packet sizes of $256$, $\num{12000}$, and $512$ bits and mean interarrival times of $1.5$, $5$ and $14$~ms, respectively, creating heterogeneous offered loads across the three traffic classes. For the load-only baseline, we use an activation load of $0.90$, a receiver-load limit of $0.95$, a minimum load ratio of $1.25$, and a five-interval persistence requirement. We set these thresholds separately from the deadline-pressure thresholds because the two cell-stress representations operate on different numerical scales and temporal dynamics.
\begin{table}[t]
    {\small
    \centering
    \begin{tabular}{ll}
    \hline
    \textbf{Parameter} & \textbf{Value} \\
    \hline
    Carrier frequency / slot & $28$ GHz / $1$ ms \\
    \gls{bs} separation & $700$ m \\
    Initial / allowable radii & $350$ / $250$-$450$ m \\
    Radius step / control period & $25$ m / $100$ ms \\
    Pressure filter $\alpha_P$ / weights $(w_{\mathrm D},w_{\mathrm Q})$
        & $0.30$ / $(0.70,0.30)$ \\
    Donor / receiver pressure & $0.70$ / $0.80$ \\
    Min. pressure ratio / persistence & $1.50$ / $2$ intervals \\
    Min. radius-update interval & $1$ s \\
    Min. effective-rate retention ratio $\beta_r$ & $0.68$ \\
    Pressure normalization $(\rho_s,\eta_0,P_{\max})$
    & $(0.009,2.8,8)$ \\
    Traffic mix \gls{urllc}/\gls{embb}/\gls{mmtc} & $25/40/35\%$ \\
    Packet deadlines \gls{urllc}/\gls{embb}/\gls{mmtc} & $1/4/10$ ms \\
    Simulation duration / trials & $60$ s / $100$ \\
    \hline
    \end{tabular}
    \caption{Key simulation parameters.}
    \label{tab:sim_params}}
    \vspace{-1.25em}
\end{table}

\subsection{Operating Scenarios}
\label{subsec:scenarios}
We evaluate fixed-cell operation, load-only \gls{dcs}, and deadline-pressure \gls{dcs} across ten scenarios, summarized in Table~\ref{tab:scenarios}, spanning a range of network densities and radio-resource configurations. S1 to S3 use $200$~MHz bandwidth, while S4 to S10 use $400$~MHz. Antenna and beam resources generally increase with deployment scale, creating operating points with different combinations of traffic demand and spatial capacity. Each scenario includes a total user population and a subset of active sources that generate packet traffic. The number of active sources increases with network density and is capped at $615$ in the largest scenarios, avoiding the assumption that all users are simultaneously active.

\subsection{Baselines and Metrics}
\label{subsec:baselines}
We first evaluate fixed-cell operation with \gls{edf}, \gls{pf}, \gls{rr}, and \gls{fcfs} to characterize scheduler behavior under heterogeneous deadline-constrained traffic and establish \gls{edf} as a common deadline-sensitive scheduler for the main \gls{dcs} study. We then hold \gls{edf} fixed across fixed-cell operation, load-only \gls{dcs}, and deadline-pressure \gls{dcs} so that scheduler choice does not confound the comparison between the two cell-stress signals. Within each scenario and Monte Carlo trial, all three modes use the same realizations of user locations, mobility, traffic classes, packet arrivals, and channel conditions. This paired design reduces trial-to-trial variation and allows performance differences to be attributed more directly to the coverage adaptation.
\begin{table}[t]
    {\small
    \centering
    \begin{tabular}{crrrrc}
    \hline
    \textbf{S} & \textbf{Users} & \textbf{Active} &
    $\mathbf{M}$ & $\mathbf{B}$ & $\mathbf{W}$ \textbf{(MHz)} \\
    \hline
    $1$  & $150$   & $72$  & $64$   & $32$   & $200$ \\
    $2$  & $500$   & $142$ & $256$  & $64$   & $200$ \\
    $3$  & $750$   & $178$ & $256$  & $128$  & $200$ \\
    $4$  & $\num{1000}$  & $208$ & $256$  & $64$   & $400$ \\
    $5$  & $\num{1000}$  & $208$ & $256$  & $128$  & $400$ \\
    $6$  & $\num{2000}$  & $307$ & $\num{1024}$ & $256$  & $400$ \\
    $7$  & $\num{5000}$  & $514$ & $\num{1024}$ & $512$  & $400$ \\
    $8$  & $\num{10000}$ & $615$ & $\num{2048}$ & $\num{1024}$ & $400$ \\
    $9$  & $\num{10000}$ & $615$ & $\num{4096}$ & $\num{2048}$ & $400$ \\
    $10$ & $\num{20000}$ & $615$ & $\num{4096}$ & $\num{4096}$ & $400$ \\
    \hline
    \end{tabular}
    \caption{Evaluation scenarios.}
    \label{tab:scenarios}}
    \vspace{-1.25em}
\end{table}
Across these evaluations, we use class-specific deadline miss rate and network throughput as the primary performance metrics. For the \gls{dcs} comparison, we additionally employ cell pressure and the number of accepted radius updates to characterize controller behavior. We use goodput, reassociated traffic sources, final cell radii, handover success, and active-user fairness as secondary diagnostics to assess whether deadline improvements are achieved without excessive reassociation or substantial degradation in other service measures. Unless stated otherwise, we report results as sample means with $95\%$ \glspl{ci} over $100$ paired trials per scenario. Relative reductions are averaged per paired trial, not taken from mean miss rates.

\subsection{Sensitivity and Ablation}
\label{subsec:auxiliary}
We evaluate two auxiliary experiments to determine whether the main findings depend on the radius step or on controller logic beyond the deadline-pressure representation. The experiments focus on S7, S8, and S10, where the strongest deadline-pressure effects are observed, and use $15$ paired trials per configuration. We first vary the radius step over $\Delta R\in{12.5,25,50}$~m to assess the effect of resizing aggressiveness on class-level performance. We then compare the pressure-only controller with a no-persistence variant and a prediction-augmented variant that additionally considers throughput, deadline deficit, and class-level safety when accepting candidate actions. Together, these experiments assess the robustness of the observed gains to the resizing increment and determine whether additional predictive logic is required.

\section{Results and Discussion}
\label{sec:results}
This section examines how the choice of cell-stress signal affects resizing behavior and network performance. We first characterize the fixed-cell scheduling environment to motivate the use of \gls{edf} in the main \gls{dcs} comparison and then compare deadline-pressure and load-only \gls{dcs} in terms of class-specific deadline misses, network throughput, and controller behavior. Finally, we use radius-step sensitivity and
controller ablation to assess the robustness of the observed gains.

\subsection{Scheduler Characterization and Main Performance}
\label{subsec:main_results}
We first compared \gls{edf}, \gls{pf}, \gls{rr}, and \gls{fcfs} under fixed-cell operation. Table~\ref{tab:scheduler_validation} shows a representative comparison for S7, where the network experiences substantial deadline stress. \gls{edf} achieved the lowest \gls{urllc} and \gls{embb} miss rates and the highest aggregate throughput, while \gls{rr} and \gls{fcfs} achieved lower \gls{mmtc} miss rates. Across all ten scenarios, \gls{edf} maintained the lowest \gls{urllc} miss rate and achieved the highest fixed-cell throughput from S2 through S10. \gls{pf} provided slightly higher throughput only in S1. We therefore selected \gls{edf} as
the common scheduler for the main \gls{dcs} comparison because it provided strong deadline performance without reducing throughput in the higher-load scenarios.

\begin{table}[t]
    {\small
    \centering
    \begin{tabular}{lrrrr}
    \hline
    \textbf{Scheduler} &
    \textbf{\gls{urllc}} &
    \textbf{\gls{embb}} &
    \textbf{\gls{mmtc}} &
    \textbf{Throughput} \\
    & \textbf{miss (\%)} &
    \textbf{miss (\%)} &
    \textbf{miss (\%)} &
    \textbf{(Mbps)} \\
    \hline
    \gls{edf}  & $12.58$ & $2.22$ & $4.68$ & $487.90$ \\
    \gls{pf}   & $44.34$ & $5.18$ & $5.06$ & $470.81$ \\
    \gls{rr}   & $43.65$ & $9.64$ & $1.18$ & $453.76$ \\
    \gls{fcfs} & $99.07$ & $42.07$ & $<0.01$ & $292.98$ \\
    \hline
    \end{tabular}
    \caption{Fixed-cell scheduler comparison in S7.}
    \label{tab:scheduler_validation}}
    \vspace{-1em}
\end{table}

\begin{figure}[t]
    \centering
    \includegraphics[width=\columnwidth]
    {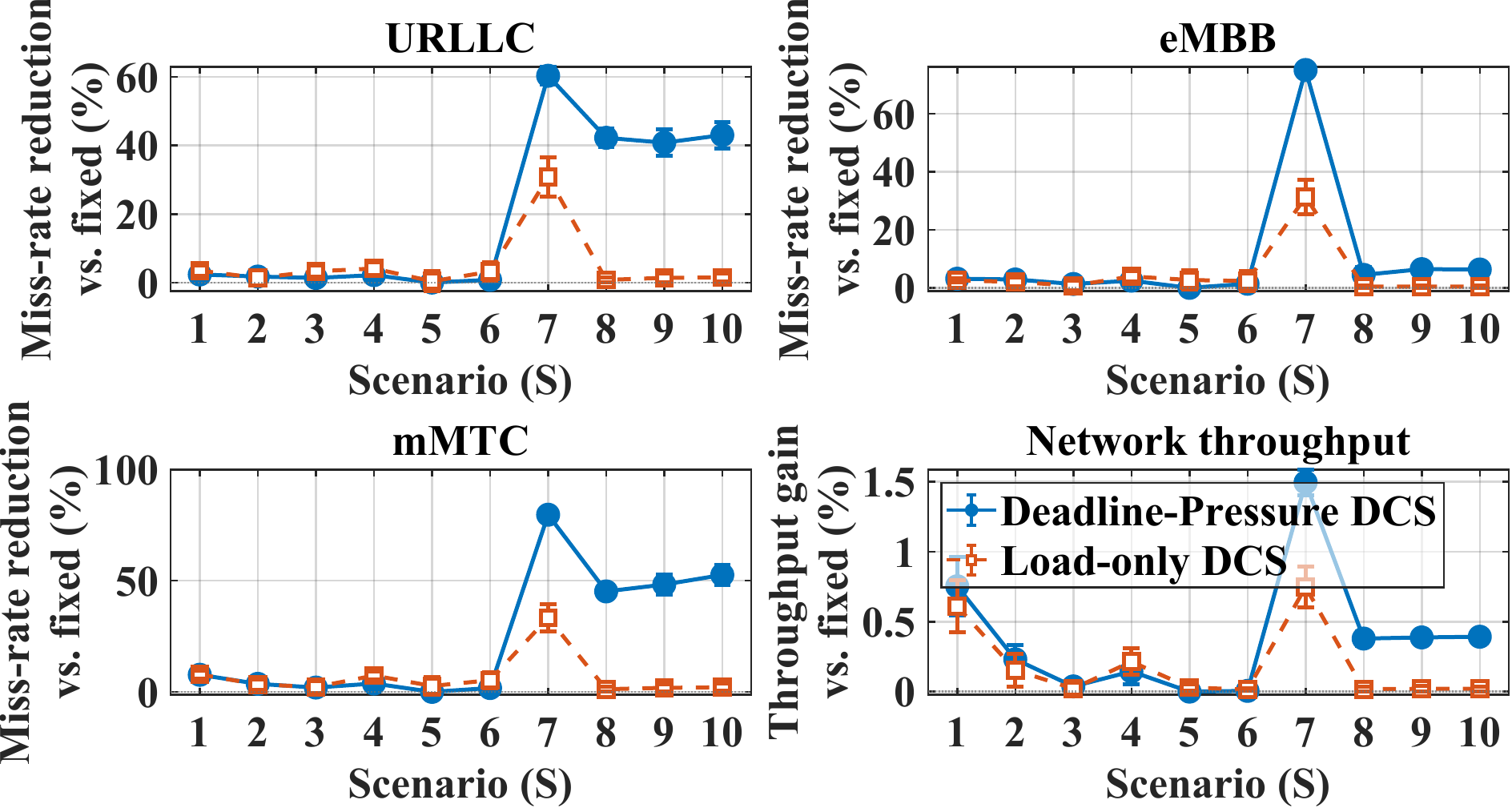}
    \caption{Deadline-pressure and load-only \gls{dcs} improvement over
    fixed-cell \gls{edf}.}
    \label{fig:main_performance}
    \vspace{-1.25em}
\end{figure}

We then held \gls{edf} fixed and compared fixed-cell operation, load-only \gls{dcs}, and deadline-pressure \gls{dcs}. Figure~\ref{fig:main_performance} reports the paired improvement of the two \gls{dcs} controllers relative to
fixed-cell \gls{edf}. In S1 to S6, the gains were generally modest, and neither cell-stress representation consistently dominated. Load-only \gls{dcs} produced larger reductions for several classes in S3, S4, and S6, while deadline-pressure \gls{dcs} remained inactive in S5 and accepted only $0.08$ radius updates per trial in S6. This behavior indicates that deadline-pressure resizing remains conservative when the deadline burden is limited.

A clear separation emerged in S7. Deadline-pressure \gls{dcs} reduced \gls{urllc}, \gls{embb}, and \gls{mmtc} miss rates by $60.3\,\%$, $75.0\,\%$, and $79.7\,\%$, respectively, compared with $30.8\,\%$, $31.4\,\%$, and $33.3\,\%$ for load-only \gls{dcs}. The absolute \gls{urllc} miss rate decreased from $12.58\,\%$ under fixed-cell operation to $4.53\,\%$ with deadline-pressure resizing. Network throughput also increased modestly, by $1.50\,\%$ under deadline-pressure \gls{dcs} compared with $0.75\,\%$ under load-only \gls{dcs}. The substantial deadline-miss reductions were therefore achieved without sacrificing aggregate throughput.

The separation remained pronounced in S8 to S10. Deadline-pressure \gls{dcs} reduced \gls{urllc} misses by approximately $41\,\%$ to $43\,\%$ and \gls{mmtc} misses by $45\,\%$ to $53\,\%$, while the corresponding load-only reductions remained near $2\,\%$ or below. Throughput gains remained positive at approximately $0.38\,\%$ to $0.39\,\%$. The smaller relative improvement for \gls{embb} reflected its already low fixed-cell miss rate in these scenarios, leaving less room for further reduction. These results show that deadline pressure was not uniformly superior, but became particularly useful when aggregate occupancy and deadline urgency provided different views of the cell state.

\subsection{Control-Signal Behavior}
\label{subsec:mechanism_results}
\begin{figure}[t]
    \centering
    \includegraphics[width=\columnwidth]
    {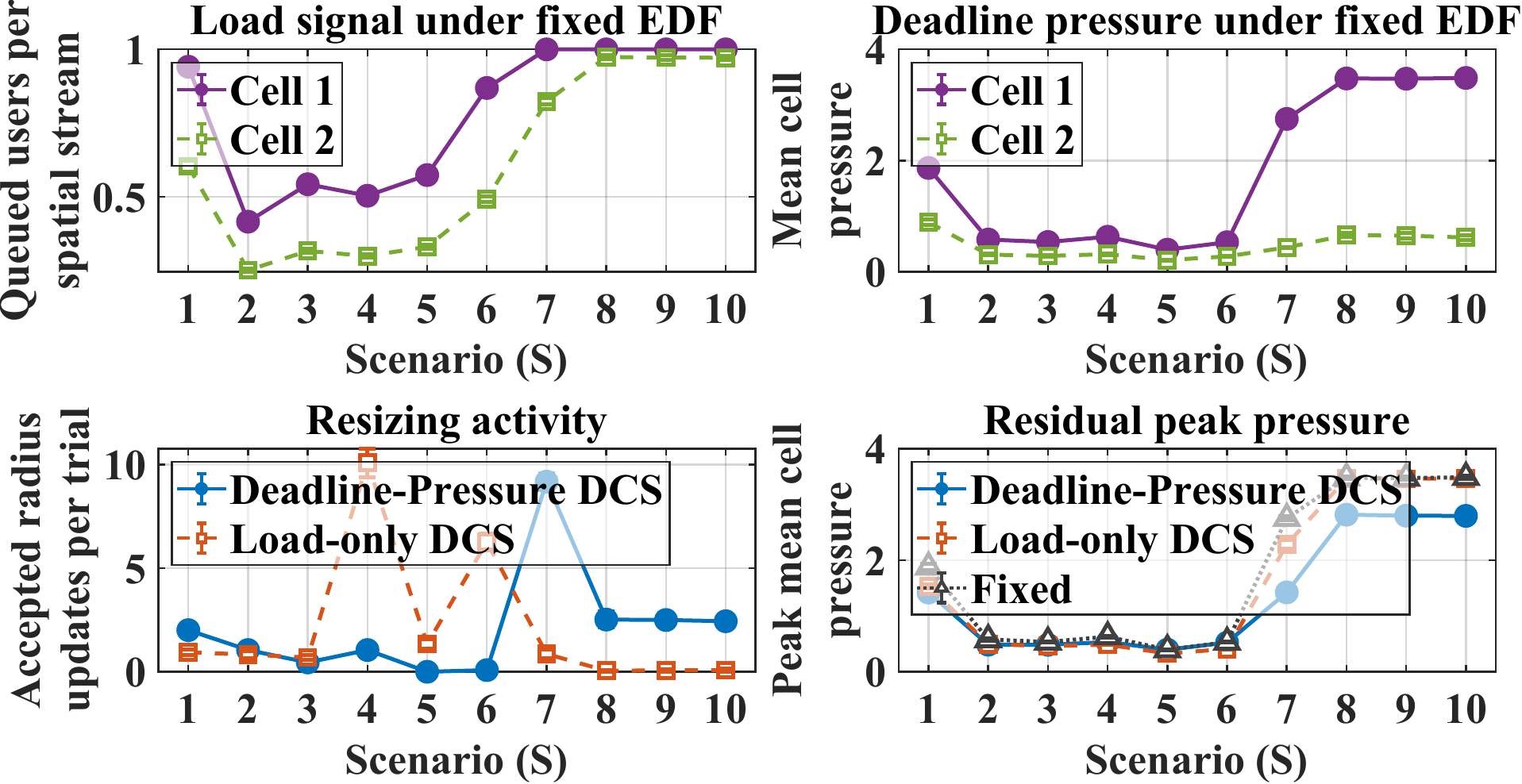}
    \caption{Control-signal behavior and resulting resizing activity.}
    \label{fig:control_mechanism}
    \vspace{-1.25em}
\end{figure}

We next examined why the two controllers diverged in the high-stress scenarios. As shown in Fig.~\ref{fig:control_mechanism}, both cells approached one queued user per available spatial stream under fixed-cell operation in S8 to S10. The load-only signal therefore represented the cells as similarly occupied. In contrast, the mean deadline pressure of Cell~1 was approximately $3.5$, while Cell~2 remained near $0.6$. Similar occupancy therefore masked a substantial difference in deadline-weighted service demand. This difference directly affected resizing activity. In S8 to S10, load-only \gls{dcs} accepted only $0.05$ to $0.08$ radius updates per trial, while deadline-pressure \gls{dcs} accepted approximately $2.4$ to $2.5$.
The contrast was strongest in S7, with $9.18$ accepted updates under deadline-pressure resizing and $0.86$ under load-only resizing. Deadline-pressure \gls{dcs} also reduced peak mean pressure by approximately $48\,\%$ in S7 and by about $19\,\%$ in S8 to S10, while load-only resizing left peak pressure close to fixed-cell operation in the largest scenarios. The performance gains in Fig.~\ref{fig:main_performance} therefore coincided
with a measurable reduction in cell-pressure imbalance rather than simply with more frequent resizing.

\subsection{Sensitivity and Ablation}
\label{subsec:robustness_results}

\begin{figure}[t]
    \centering
    \includegraphics[width=\columnwidth]
    {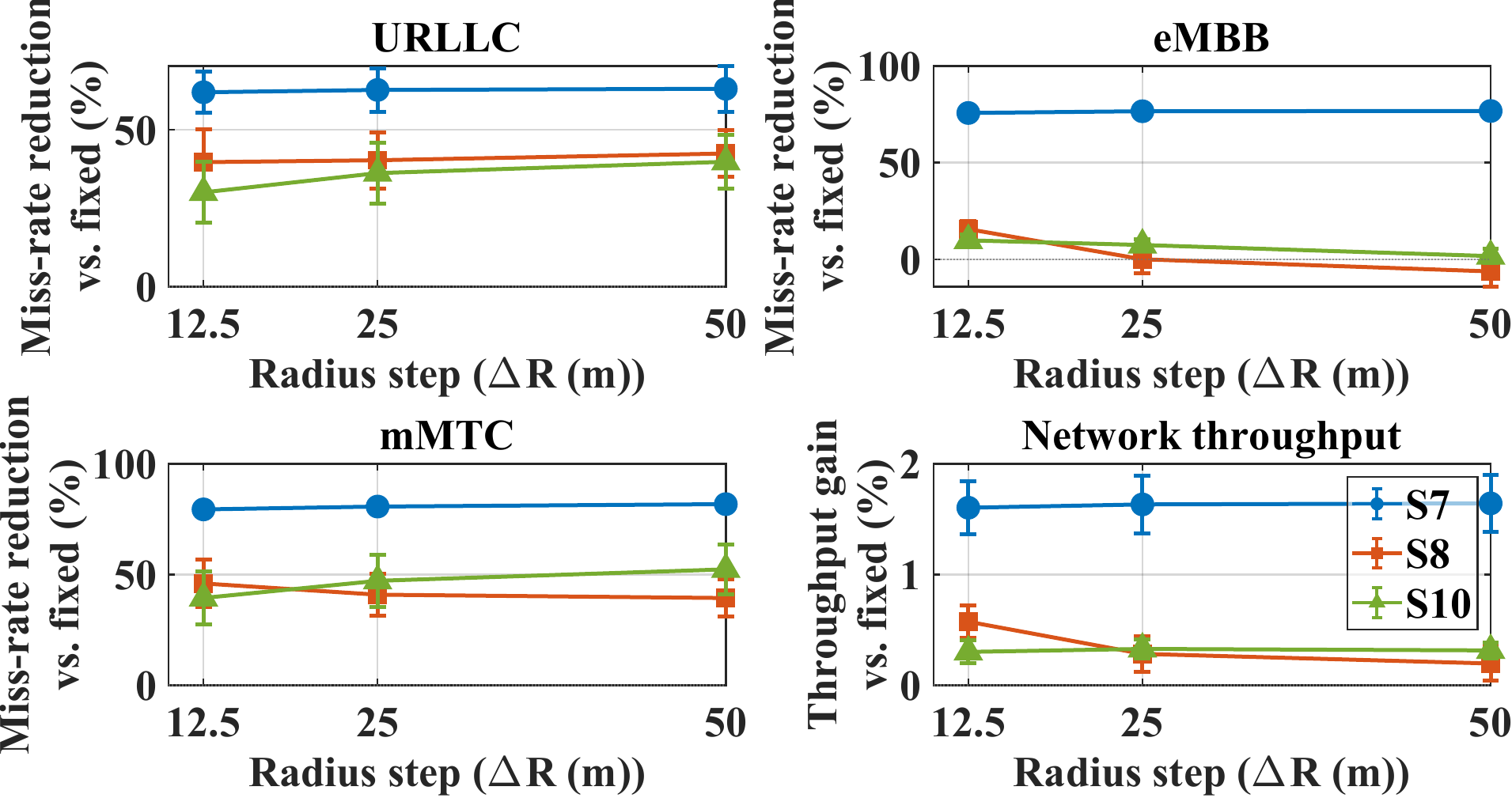}
    \caption{Sensitivity to the radius increment in S7, S8, and S10.}
    \label{fig:radius_sensitivity}
     \vspace{-1.25em}
\end{figure}

We next varied the radius step over $\Delta R\in\{12.5,25,50\}$~m in S7, S8, and S10, as shown in
Fig.~\ref{fig:radius_sensitivity}. In S7, the results remained stable across the tested increments, with the \gls{urllc} miss reduction near $62\,\%$ to $63\,\%$ and the throughput gain close to $1.6\,\%$. The higher-density scenarios showed greater class-level sensitivity. Larger radius steps generally increased the \gls{urllc} and \gls{mmtc} improvements, while the
\gls{embb} response was more variable. In S8, for example, the mean \gls{embb} improvement decreased with $\Delta R$ and became slightly negative at $50$~m, although the corresponding confidence interval was broad. We therefore found that the main \gls{urllc} and \gls{mmtc} gains persisted across the tested increments, while the $25$~m setting represented a moderate operating point rather than a scenario-specific optimum.

\begin{figure}[t]
    \centering
    \includegraphics[width=\columnwidth]
    {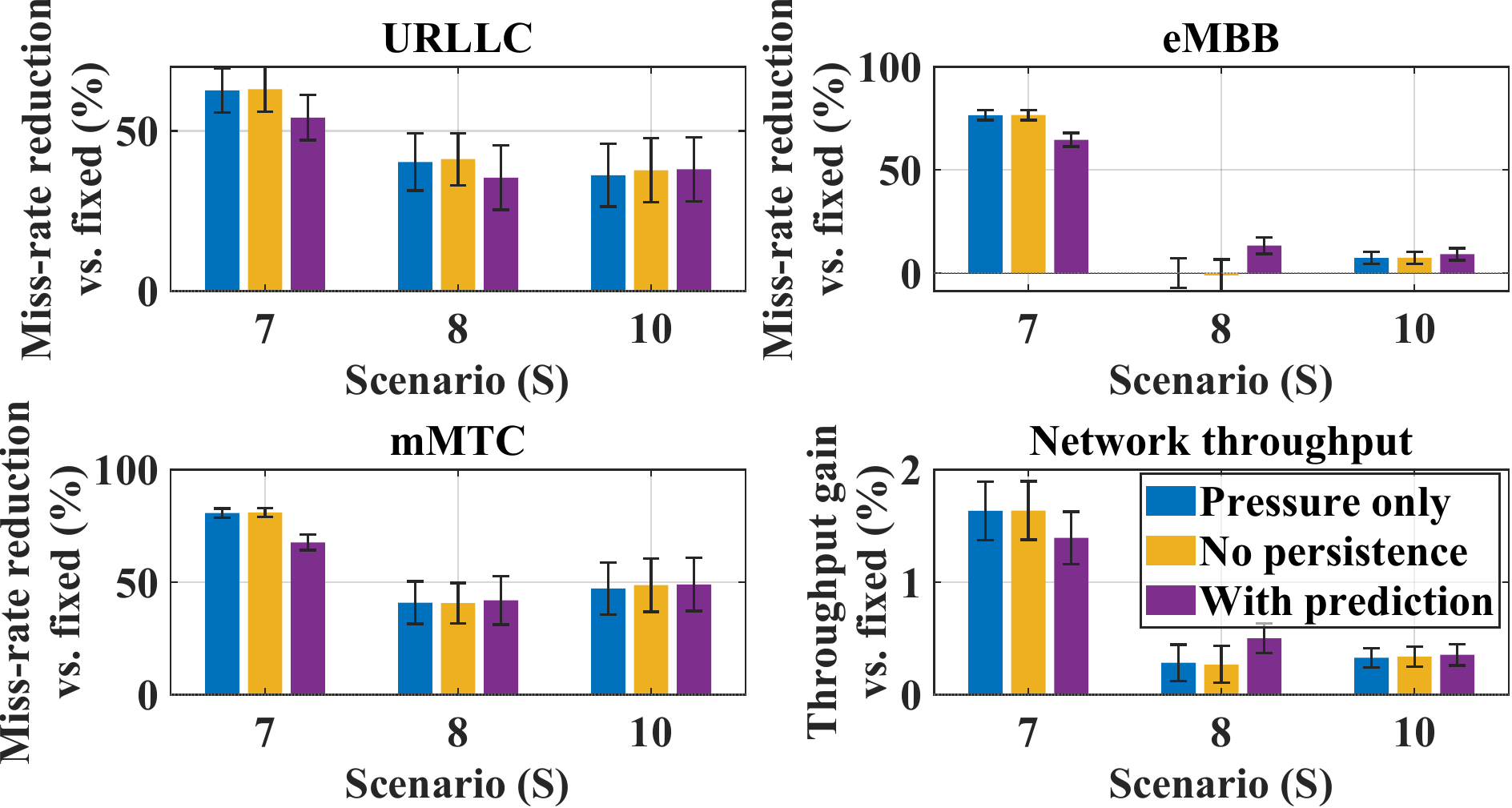}
    \caption{Ablation of persistence and prediction in S7, S8, and S10.}
    \label{fig:controller_ablation}
    \vspace{-1.25em}
\end{figure}

We finally evaluated whether the observed gains depended on controller logic beyond the deadline-pressure representation. Figure~\ref{fig:controller_ablation} shows that removing the persistence requirement produced performance close to the pressure-only controller across S7, S8, and S10. We therefore found that persistence was not responsible for the observed gains and could be retained as a safeguard against short-lived pressure changes. Adding prediction-based acceptance criteria changed the class-level tradeoff but did not provide a consistent advantage. In S7, the prediction-augmented controller reduced the improvements of all three traffic classes and lowered the throughput gain. In S8, it improved \gls{embb} performance and throughput while reducing the \gls{urllc} improvement, while the differences in S10 were comparatively small. The ablation results therefore indicate that the principal benefit arose from the deadline-pressure representation rather than from additional predictive decision logic.

Overall, we found that aggregate load was informative when queue occupancy and deadline urgency evolved similarly. When neighboring cells became similarly occupied but experienced substantially different deadline-weighted service demands, however, load alone could suppress useful resizing decisions. Deadline pressure exposed this asymmetry and enabled coverage adaptation in operating conditions where the load-only controller became largely inactive.
\section{Conclusion}
\label{sec:conclusion}
This paper examined whether aggregate load alone is sufficient to guide \gls{dcs} under heterogeneous deadline-constrained traffic. The results show that load-only and deadline-pressure resizing behave similarly under moderate stress but diverge when neighboring cells have comparable occupancy and substantially different deadline pressure. In the high-stress scenarios, deadline-pressure \gls{dcs} achieves \gls{urllc} deadline-miss reductions of $40.8\,\%$ to $60.3\,\%$ and \gls{mmtc} reductions of $45.2\,\%$ to $79.7\,\%$, while maintaining positive throughput gains. The \gls{embb} response is more variable because its fixed-cell miss rate is already low in several scenarios. Sensitivity and ablation results further show that the main benefit arises from the deadline-aware representation of cell stress rather than additional predictive logic. Several extensions remain open. Deadline-pressure \gls{dcs} can be generalized to $N$-cell deployments by ranking candidate receivers according to available service capacity and coordinating simultaneous resizing across overlapping cell boundaries. The pressure signal can also be class-weighted to reflect the differing service requirements of \gls{urllc}, \gls{embb}, and \gls{mmtc} traffic, while the activation and persistence thresholds can be adapted online rather than held fixed across scenarios. These extensions can further assess the applicability of deadline pressure as a control signal for larger and more dynamic deployments.

\begin{spacing}{0.88}
\bibliographystyle{IEEEtran}
\bibliography{references}
\end{spacing}
\end{document}